\documentclass[preprint,11pt]{elsarticle}

\usepackage[T1]{fontenc}
\usepackage{lmodern,amsmath,amssymb,amsthm}
\usepackage{aliascnt}
\usepackage{tikz}
\usepackage{subcaption}

\usepackage[hidelinks]{hyperref}
\usepackage[capitalise,nameinlink,noabbrev]{cleveref}

\journal{Discrete Applied Mathematics}
\newtheorem{theorem}{Theorem}
\newaliascnt{lemma}{theorem}
\newtheorem{lemma}[lemma]{Lemma}
\aliascntresetthe{lemma}
\newaliascnt{corollary}{theorem}
\newtheorem{corollary}[corollary]{Corollary}
\aliascntresetthe{corollary}
\crefname{lemma}{Lemma}{Lemmas}
\crefname{corollary}{Corollary}{Corollaries}
\newcommand{\fvs}{\operatorname{fvs}}
\newcommand{\hc}{\textnormal{\textsc{Hamiltonian Cycle}}}
\newcommand{\gtsp}{\textnormal{\textsc{Graphical TSP}}}
\newcommand{\collapse}{\mathrm{NP}\subseteq\mathrm{coNP}/\mathrm{poly}}
\newcommand{\DOI}[1]{\href{https://doi.org/#1}{doi:\nolinkurl{#1}}}

\begin{document}
\begin{frontmatter}

\title{Kernelization of Hamiltonian Cycle and the Graphical Traveling Salesman Problem parameterized by feedback vertex number}
\author[msu]{Daniel Skachkov\corref{cor1}}
\ead{skachkovda@my.msu.ru}

\author[msu]{Yuriy Dorn}
\ead{dornyv@my.msu.ru}

\cortext[cor1]{Corresponding author}

\affiliation[msu]{
  organization={MSU Institute for Artificial Intelligence},
  addressline={27 Lomonosovsky Prospekt, Building 1},
  city={Moscow},
  postcode={119192},
  country={Russia}
}

\begin{abstract}
We study the Graphical Traveling Salesman Problem (Graphical TSP) and Hamiltonian Cycle,
parameterized by the minimum number $k$ of vertices whose deletion leaves
a forest. For Graphical TSP, we rule out a polynomial
compression, and hence a polynomial kernel, unless $\collapse$.
This holds even for unit edge lengths. The proof uses a reduction from
Set Cover parameterized by the universe size. For Hamiltonian Cycle,
we give a deterministic polynomial kernel with $O(k^6)$ vertices and
$O(k^7)$ edges. For each fixed integer $t\ge0$, let
$\delta_t(G)=\min\{|X|:\operatorname{tw}(G-X)\le t\}$, where
$\operatorname{tw}$ denotes treewidth. Together with known results,
our bounds give a classification for these parameters: unless
$\collapse$, Hamiltonian Cycle admits a polynomial kernel
parameterized by $\delta_t$ exactly for $t=0,1$, whereas Graphical
TSP admits one exactly for $t=0$.
\end{abstract}

\end{frontmatter}

\section{Introduction}\label{sec:intro}

The Graphical Traveling Salesman Problem asks whether a given graph contains a closed walk of length at most a given budget that visits every vertex. With unit edge lengths
and budget equal to the number of vertices, it coincides with \hc\
on graphs with at least three vertices. We show that these problems differ in their kernelization
complexity when parameterized by the minimum size of a feedback vertex
set: \hc\ admits a polynomial kernel, whereas \gtsp\ does not,
unless $\collapse$.

All graphs are finite, simple and undirected, unless otherwise stated. Write $\fvs(G)$ for the
minimum size of a \emph{feedback vertex set}, a set $X$ such that $G-X$
is a forest. In \hc\ the input is a graph $G$, and the question is
whether $G$ has a simple cycle through all its vertices. In \gtsp\ the input is
a connected graph $G$ with positive integer edge lengths and an integer
budget $b$, both given in binary. The question is whether there is a
closed walk of length at most $b$ that visits every vertex. Vertices and
edges may be visited more than once.

A \emph{polynomial kernelization} is a polynomial-time algorithm that maps
each instance to an equivalent instance of the same problem whose
encoding length and parameter are bounded by a polynomial in the
original parameter. Its output is called a \emph{polynomial kernel}.
A \emph{polynomial compression} may instead output
a string for any fixed decision problem, with the same bound on its
length. Thus kernelization is a special case of compression. Our main parameter is $\fvs(G)$. The kernelization algorithm for \hc\ takes only $G$ as input.

Bodlaender, Jansen and Kratsch~\cite{bjk} gave a polynomial kernel for
\hc\ parameterized by vertex cover number. They also ruled out a
polynomial kernel parameterized by the number of vertices that must be
deleted to obtain an outerplanar graph, unless $\collapse$. They asked
what happens between these cases, when deleting the vertices leaves a
forest. Bla\v{z}ej et al.~\cite{blazej} studied the corresponding question for
\gtsp. They obtained polynomial kernels for deletion to components of
bounded size and for the minimum number of \emph{edges} whose removal
leaves a forest. They explicitly asked about deletion of vertices
instead~\cite{blazej}. For the vertex
cover parameter $\tau$, van Bevern and Skachkov~\cite{vanbevern} gave
a kernel for \gtsp\ with $O(\tau^2)$ vertices.

Our main results are the following two theorems.

\begin{theorem}\label{thm:hc}
Let $k=\fvs(G)$. For \hc, there is a deterministic polynomial kernel with $O(k^6)$ vertices and
$O(k^7)$ edges. An adjacency-list encoding uses $O(k^7\log k)$ bits.
\end{theorem}

\begin{theorem}\label{thm:tsp}
Unless $\collapse$, \gtsp\ has no polynomial compression parameterized
by $\fvs(G)$, even if all edges have length one.
\end{theorem}

In \cref{sec:tsp}, we prove \cref{thm:tsp} by a reduction from \textsc{Set Cover}, parameterized by the universe size. In \cref{sec:ham}, we provide the kernelization claimed in \cref{thm:hc}.

In developing the kernelization for \hc, we used ChatGPT (OpenAI, GPT-6.2) to explore alternative edge-marking rules and
to examine when moving a cut preserves connectivity. We checked the suggested arguments and verified the final proof.

We also used ChatGPT (OpenAI, GPT-6.2) to help develop the reduction from \textsc{Set Cover} to \gtsp.

\section{Graphical TSP}\label{sec:tsp}

Recall that \textsc{Set Cover} asks whether at most $q$ members of a
given set family $\mathcal S$ cover a specified universe $U$.
We construct a graph from $\mathcal S$ so that its shortest
tour length determines the minimum number of sets needed to cover
their union. We then use this construction to transfer the known
compression lower bound for \textsc{Set Cover} to \gtsp.

Let $\mathcal S=(S_1,\ldots,S_m)$ be a list of nonempty finite sets,
where $m\ge 1$. Write
\[
U=\bigcup_{i=1}^m S_i,
\qquad
I=\sum_{i=1}^m |S_i|.
\]

We construct a graph $G$ with unit edge lengths. For each element
$a\in U$, create one vertex, also denoted by $a$. We call these
vertices \emph{terminals}. Every set containing $a$ uses the same
terminal $a$. Add one more vertex $r$, called the \emph{root}.

For each entry $S=S_i$ of $\mathcal S$, put $s=|S|$ and list the
elements of $S$ in any order as $a_1,\ldots,a_s$. For each
$j=1,\ldots,s$, add four new vertices $p_j,u_j,v_j,q_j$ and the five
edges of the cycle
\[
a_j p_j u_j v_j q_j a_j.
\]
Thus, for each pair $(i,j)$, we create four new vertices. We omit $i$ from their labels while $S_i$ is fixed.

Join each consecutive pair of cycles by an edge from $v_j$ to
$u_{j+1}$. Connect the first and last cycles to $r$ by the edges
$ru_1$ and $v_s r$. We call these $s+1$ edges the \emph{links}
for $S$. \cref{fig:set-links} illustrates the construction for $s=2$.

\begin{figure}[htbp]
\centering
\begin{tikzpicture}[
  font=\small,
  vertex/.style={circle,fill=black,inner sep=0pt,minimum size=3pt},
  cycle edge/.style={line width=.55pt},
  link/.style={draw=black,dashed,line width=.7pt}
]
\foreach \j/\x in {1/0,2/3.2} {
  \node[vertex,label=above:$a_{\j}$] (a\j) at (\x,1.45) {};
  \node[vertex,label=left:$p_{\j}$] (p\j) at (\x-.65,.8) {};
  \node[vertex,label=right:$q_{\j}$] (q\j) at (\x+.65,.8) {};
  \node[vertex,label=below left:$u_{\j}$] (u\j) at (\x-.65,0) {};
  \node[vertex,label=below right:$v_{\j}$] (v\j) at (\x+.65,0) {};
  \draw[cycle edge]
    (a\j) -- (p\j) -- (u\j) -- (v\j) -- (q\j) -- (a\j);
}

\node[vertex,label=below:$r$] (r) at (1.6,-1.1) {};
\draw[link] (r) -- (u1);
\draw[link] (v1) -- (u2);
\draw[link] (v2) -- (r);
\end{tikzpicture}
\caption{The subgraph for $S=\{a_1,a_2\}$. The dashed edges
$ru_1$, $v_1u_2$, and $v_2r$ are the links of $S$. \textit{The authors used ChatGPT (OpenAI, GPT-6.2) to draft the TikZ code}.}
\label{fig:set-links}
\end{figure}
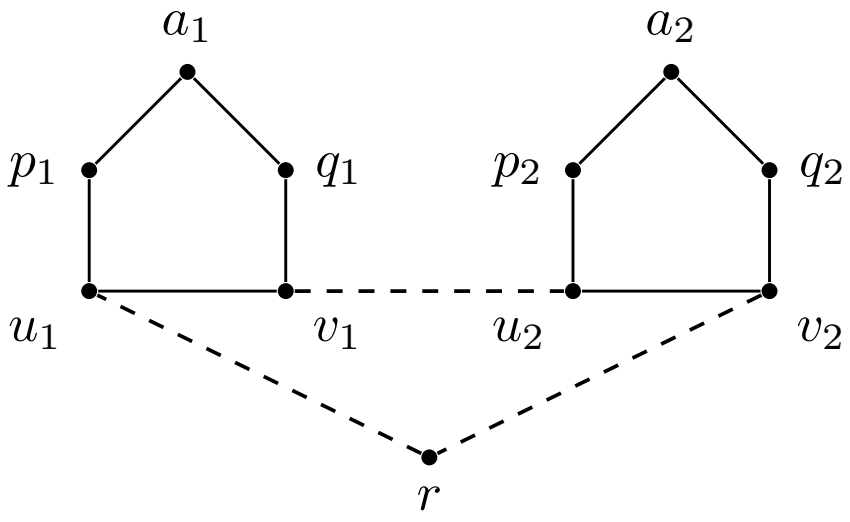

\begin{figure}[htb]
\centering
\newcommand{\drawcyclechoice}[2]{%
  \begin{tikzpicture}[
    font=\small,
    vertex/.style={circle,fill=black,inner sep=0pt,minimum size=3pt},
    used/.style={line width=.8pt},
    unused/.style={densely dotted,line width=.55pt}
  ]
    \foreach \j/\x in {1/0,2/2.75} {
      \node[vertex,label=above:$a_{\j}$] (a\j) at (\x,1.45) {};
      \node[vertex,label=left:$p_{\j}$] (p\j) at (\x-.62,.85) {};
      \node[vertex,label=right:$q_{\j}$] (q\j) at (\x+.62,.85) {};
      \node[vertex,label=below left:$u_{\j}$] (u\j) at (\x-.62,0) {};
      \node[vertex,label=below right:$v_{\j}$] (v\j) at (\x+.62,0) {};
      \draw[used] (u\j) -- (p\j) -- (a\j) -- (q\j) -- (v\j);
      \draw[#1] (u\j) -- (v\j);
    }
    \node[vertex,label=below:$r$] (r) at (1.375,-.8) {};
    \draw[#2] (u1) -- (r) -- (v2);
    \draw[#2] (v1) -- (u2);
  \end{tikzpicture}%
}

\begin{subfigure}[t]{.45\linewidth}
  \centering
  \drawcyclechoice{used}{unused}
  \caption{$S\notin\mathcal S^*$.}
  \label{fig:cycles-separate}
\end{subfigure}
\hfill
\begin{subfigure}[t]{.45\linewidth}
  \centering
  \drawcyclechoice{unused}{used}
  \caption{$S\in\mathcal S^*$.}
  \label{fig:cycles-joined}
\end{subfigure}
\caption{The two choices for $S=\{a_1,a_2\}$, where $\mathcal S^*$
is a minimum cover. Dotted edges are deleted and solid edges are kept. \textit{The authors used ChatGPT (OpenAI, GPT-6.2) to draft the TikZ code}.}
\label{fig:cycles}
\end{figure}
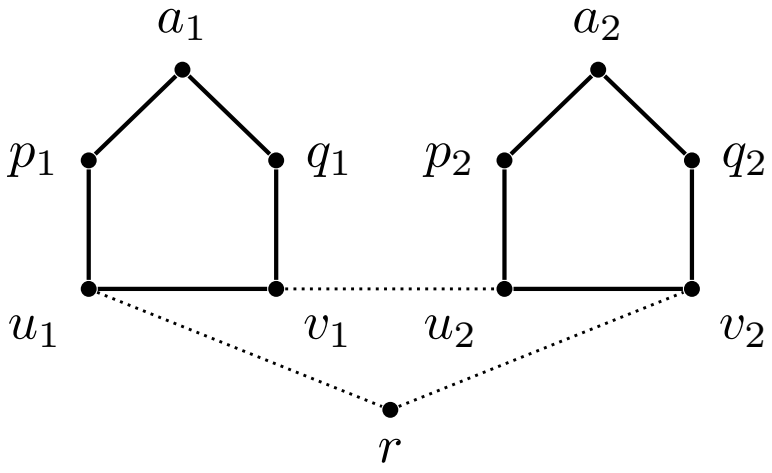
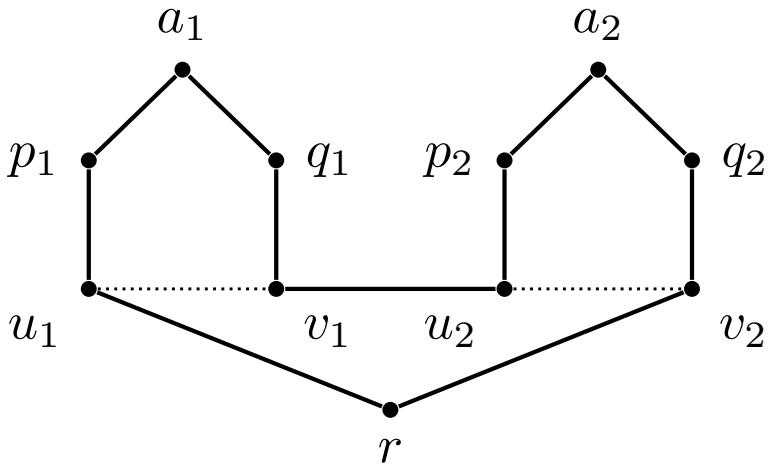

For each $S_i$, these cycles together with its links form a connected subgraph
containing $r$. These subgraphs together contain every vertex of $G$,
so $G$ is connected.

Let $X=U\cup\{r\}$. Deleting $X$ leaves one component for each
entry $S$ of $\mathcal S$. In this component, the vertices
$u_1,v_1,\ldots,u_s,v_s$ form a path in that order. For each
$j=1,\ldots,s$, the vertex $p_j$ is a leaf attached to $u_j$, and
$q_j$ is a leaf attached to $v_j$. Thus each component is a
caterpillar of maximum degree at most three, and
$\fvs(G)\le |X|=|U|+1$.

\begin{lemma}\label{lem:length}
Let $\tau$ be the minimum number of sets in $\mathcal S$ whose union
is $U$. The shortest closed walk visiting every vertex of $G$ has length
$5I+\tau$.
\end{lemma}

\begin{proof}
Fix any minimum cover $\mathcal S^*$. We build a connected spanning
subgraph as follows. For each set $S\in\mathcal S^*$, keep only the paths
$u_j p_j a_j q_j v_j$ for $j=1,\ldots,s$, together with all $s+1$
links of $S$, as shown in \cref{fig:cycles-joined}. For every
other set, keep only its $s$ cycles, as shown in \cref{fig:cycles-separate}.
The resulting subgraph is connected and spans $G$, and all its degrees
are even. It therefore has an Euler tour of length $5I+\tau$.

Conversely, any closed spanning walk in $G$ determines a multigraph $H$,
where the multiplicity $\mu(e)$ of an edge is the number of times the
walk traverses it. Multiplicity zero means that the edge is absent from
$H$. This multigraph is connected, and every vertex
has positive even degree $d(v)$. For any $S\in \mathcal S$, let $L_S$ be the total
multiplicity of the edges introduced for $S$, including its links.
We will show that $L_S\ge 5s$, with equality only when these edges
form the $s$ separate cycles, each used once.

First, for each $j$ we have
\[
d(p_j)+d(u_j)+\mu(a_jp_j)\ge 5.
\]
Indeed, if $\mu(a_jp_j)\ge 1$, this follows from
$d(p_j),d(u_j)\ge 2$. If $\mu(a_jp_j)=0$, then $p_j$ is incident
only with $u_j$, so $\mu(p_ju_j)=d(p_j)\ge 2$.
Since $H$ is connected, there must also be an edge from $u_j$
to some other vertex. Thus $d(u_j)\ge 3$, and its evenness gives
$d(u_j)\ge 4$. The sum is therefore at least six.

By symmetry, the same holds for $d(q_j)+d(v_j)+\mu(a_jq_j)$.

The following sum counts each edge introduced for $S$ exactly twice:
\[
\begin{aligned}
2L_S
={}&\sum_{j=1}^s
  \bigl(d(p_j)+d(u_j)+\mu(a_jp_j)\bigr)\\
 &+\sum_{j=1}^s
  \bigl(d(q_j)+d(v_j)+\mu(a_jq_j)\bigr)
  +\mu(ru_1)+\mu(v_s r)
\ge 10s.
\end{aligned}
\]
Hence $L_S\ge 5s$.

If $L_S=5s$, then $\mu(ru_1)=\mu(v_s r)=0$, and every term in the two sums equals five.
The preceding argument and its symmetric counterpart imply that
$\mu(a_jp_j),\mu(a_jq_j)\ge1$. Since each term equals five, we have
\[
\mu(a_jp_j)=\mu(p_ju_j)=\mu(a_jq_j)=\mu(q_jv_j)=1.
\]
Since $ru_1$ is unused, the degree condition at $u_1$ forces
$\mu(u_1v_1)=1$. The degree condition at $v_1$ then forces the next
link to be unused. Continuing along the path
$u_1v_1u_2v_2\cdots u_sv_s$, we obtain
$\mu(u_jv_j)=1$ for every $j$, while all links are unused.
Thus the edges introduced for $S$ form exactly the separate cycles in $H$.

Let
\[
\mathcal T=\{S\in\mathcal S:L_S>5|S|\}.
\]
This family covers $U$. Otherwise, for an uncovered terminal $a$,
the cycles containing $a$ would form a connected component disjoint
from $r$, contradicting the connectivity of $H$.

Consequently, $|\mathcal T|\ge\tau$. Since every $L_S$ is an integer,
the length of the walk is at least
\[
\sum_{S\in\mathcal S}L_S
\ge 5I+|\mathcal T|
\ge 5I+\tau.
\]
\end{proof}

\begin{proof}[Proof of \cref{thm:tsp}]
We reduce from \textsc{Set Cover} parameterized by the universe size.
This problem has no polynomial compression unless $\collapse$,
by the composition of Dom, Lokshtanov and Saurabh~\cite{dls}
and the OR-compression theorem of Fortnow and Santhanam~\cite{fortnow}.

Let $(U,\mathcal S,q)$ be a \textsc{Set Cover} instance. The question
is whether at most $q$ sets from $\mathcal S$ cover $U$. Trivial instances can be decided directly
and mapped to fixed yes- or no-instances.
Thus we assume that $U$ is nonempty, every set in $\mathcal S$ is
nonempty, and their union is $U$.

Construct $G$ as above and set
\[
I=\sum_{S\in\mathcal S}|S|,
\qquad
b=5I+q.
\]
By \cref{lem:length}, $G$ has a closed spanning walk of length
at most $b$ if and only if $\mathcal S$ has a cover of size at most $q$.

The construction of $G$ takes polynomial time. All edges have length one,
and deleting $X=U\cup\{r\}$ leaves caterpillars of maximum degree
at most three. A polynomial compression parameterized by $|X|$ would
therefore give a polynomial compression for \textsc{Set Cover}
parameterized by $|U|$, since $|X|=|U|+1$. This would imply
$\collapse$. The same holds for $\fvs(G)$, because
$\fvs(G)\le |X|$.
\end{proof}

\section{Hamiltonian Cycle}\label{sec:ham}

Let $G$ be a simple undirected graph and let $k=\fvs(G)$.
Our algorithm first finds a set $Y$ of $O(k)$ vertices whose
deletion leaves $O(k)$ paths. It then marks polynomially many
edges on these paths so that, if $G$ has a Hamiltonian cycle,
it has one that uses every unmarked path edge.

The unmarked edges form path segments that this cycle traverses
in full. We can therefore delete all edges from $Y$ to the
internal vertices of these segments. These vertices now have
degree two, so we can shorten the segments while preserving
Hamiltonicity. Since there are only polynomially many marked
edges and $O(k)$ paths, the resulting graph has polynomially
many vertices.

\subsection{Reducing the graph to paths}

If $G$ has at most two vertices, we reject. Here and below,
\emph{rejection} means returning a fixed small no-instance.
Compute a feedback vertex set $X$ of size at most $2k$ using
the algorithm of Bafna, Berman, and Fujito~\cite{bafna}.
If $X$ is empty, then $G$ is a forest and we reject.

Let $B$ be the set of vertices of degree at least three in the
forest $G-X$. By the degree sum formula, a forest has at least
as many leaves as vertices of degree at least
three. In a Hamiltonian cycle, each leaf of
$G-X$ needs an edge to $X$. Since the cycle uses at most
$2|X|$ edges between $X$ and $G-X$, we reject if $|B|>2|X|$.

Put $Y=X\cup B$ and $K=|Y|$. Then $K\le 3|X|\le 6k$, and
every component of $G-Y$ is a path, possibly a single vertex.
If $G-Y$ is empty, we return $G$, which has only $K=O(k)$ vertices.

Deleting $Y$ from a Hamiltonian cycle leaves at most $K$ path
segments. Every component of $G-Y$ contains at least one of
these segments. Thus we reject if the number $c$ of paths in
$G-Y$ exceeds $K$. From now on, $1\le c\le K$.

\subsection{Cuts and their types}\label{sec:cuts}

Choose a direction for each path of $G-Y$ and order the paths
arbitrarily. Enumerate their edges as $e_1,\ldots,e_N$, following
each path from left to right before moving to the next. Throughout,
``left'' and ``right'' refer to these chosen directions, and ``earlier''
refers to a smaller edge index in this global order.

A Hamiltonian cycle $H$ \emph{cuts} a path edge if it does not
use that edge. We also place a \emph{virtual cut} between each pair of
consecutive paths in the chosen order. These $c-1$ cuts are
fixed separators, not graph edges. Unless stated otherwise, a
\emph{cut} means a real cut, not virtual. Let $m$ be the number of real cuts.
Then $H-Y$ has $m+c$ components, so there are
\[
                         m+c-1\le K-1
\]
real and virtual cuts in total. We call the components of $H-Y$
\emph{segments}. Each end of a segment has an edge to $Y$, called its
\emph{attachment}. For a one-vertex segment, distinguish its left
and right ends and assign one of its two attachments to each end.
If $e=uv$ is a cut, with $u$ on the left,
let $ua$ and $vb$ be the attachments of the two ends incident to
this cut. We call $A=(a,b)$ its \emph{type}, allowing $a=b$.

For each $A=(a,b)\in Y^2$, define
\[
 D(A)=\{\,e_j=uv:\ u\text{ is left of }v,
                         \ ua,vb\in E(G)\,\}.
\]
An edge in $D(A)$ is \emph{admissible for $A$}.
The type of a cut records its actual attachments. Admissibility
depends only on $G$, and an edge may be admissible for several
types.

\subsection{Erasing and adding cuts}

We will also use intermediate multigraphs that are spanning unions
of cycles. We allow parallel edges and auxiliary edges with both
ends in $Y$, including loops. A loop counts twice towards the degree.
Each path edge from $G-Y$ is still used at most once, and every
nonauxiliary edge is a copy of an edge of $G$. We note that Hamiltonian cycles also satisfy the listed conditions. Cuts, segments, and attachments are defined analogously to their definitions for $H$.

To \emph{erase} a cut $e=uv$ of type $(a,b)$ from such a graph $Q$,
replace its attachments $ua,vb$ by $uv$ and a new auxiliary
edge $\gamma$ with endpoints $(a,b)$:
\[
              \mathsf E_\gamma(Q,e)
                   =Q-\{ua,vb\}+\{e,\gamma\}.
\]
The auxiliary edge remembers the order $(a,b)$. It is kept
as a separate copy even if another edge has the same endpoints.

To \emph{add} a cut of this type at a used edge $f=pq\in D((a,b))$,
with $p$ on the left, use the reverse replacement:
\[
              \mathsf A_\gamma(Q,f)
                   =Q-\{f,\gamma\}+\{pa,qb\}.
\]
Here $Q$ must contain $\gamma$. The new attachments are
$pa$ at $p$ and $qb$ at $q$. Adding a cut back at
the edge where it was erased restores the original graph,
and erasing a newly added cut undoes its addition.

Both operations preserve all degrees. Starting from a Hamiltonian
cycle, we therefore always obtain a spanning union of cycles.
Each operation changes the number of cycles by at most one.
Since $G$ has at least three vertices, a connected result with no
auxiliary edges is a Hamiltonian cycle of $G$.

\subsection{Keeping the graph connected}

Let $F$ be an intermediate graph with one or two cycles, obtained
from a Hamiltonian cycle by the operations above. Fix an auxiliary
edge $\gamma$ of $F$ with ordered endpoints $(a,b)$.
Call a segment of $F-Y$ \emph{good} for $(F,\gamma)$ if the following holds:
\begin{itemize}
\item If $F$ has two cycles, a segment is good when it lies
      on the cycle not containing $\gamma$.
\item If $F$ has one cycle, orient it along $\gamma$ from
      $a$ to $b$. A segment is good when the cycle traverses
      it from left to right.
\end{itemize}
For a one-vertex segment, left-to-right traversal means entering
through its assigned left attachment and leaving through its
right attachment.

\begin{figure}[htbp]
\centering
\tikzset{
  cut vertex/.style={circle,fill=black,inner sep=0pt,
                     minimum size=3.5pt},
  remaining path/.style={draw=black!65,line width=.65pt},
  deleted edge/.style={draw=black!55,densely dashed,line width=.6pt},
  new attachment/.style={draw=black,line width=1.2pt}
}
\newcommand{\drawcutcase}[1]{%
  \begin{tikzpicture}[x=1cm,y=1cm,font=\small,>=stealth,
                      line cap=round,line join=round]
    \path[use as bounding box] (-1.65,-4.15) rectangle (1.65,1.6);
    \foreach \stage/\shift in {0/0,1/-2.7} {
      \begin{scope}[yshift=\shift cm]
        \node[cut vertex,label=above left:$a$]  (a) at (-.7,.55) {};
        \node[cut vertex,label=above right:$b$] (b) at ( .7,.55) {};
        \node[cut vertex,label=below left:$p$]  (p) at (-.7,-.55) {};
        \node[cut vertex,label=below right:$q$] (q) at ( .7,-.55) {};

        \ifcase#1\relax
        \or
          \draw[remaining path]
            (a) .. controls (-.45,1.1) and (.45,1.1) .. (b);
          \draw[remaining path]
            (p) .. controls (-.45,-1.1) and (.45,-1.1) .. (q);
        \or
          \draw[remaining path] (b) -- (p);
          \draw[remaining path,
                preaction={draw=white,line width=3pt}] (q) -- (a);
        \or
          \draw[remaining path]
            (p) .. controls (-1.3,-.25) and (-1.3,.25) .. (a);
          \draw[remaining path]
            (b) .. controls (1.3,.25) and (1.3,-.25) .. (q);
        \fi

        \ifnum\stage=0
          \ifnum#1=1
            \draw[deleted edge] (a) -- node[above] {$\gamma$} (b);
            \draw[deleted edge] (p) -- node[below] {$f$} (q);
          \else
            \draw[deleted edge,->] (a) -- node[above] {$\gamma$} (b);
            \ifnum#1=2
              \draw[deleted edge,->] (p) -- node[below] {$f$} (q);
            \else
              \draw[deleted edge,->] (q) -- node[below] {$f$} (p);
            \fi
          \fi
        \else
          \draw[new attachment] (p) -- (a) (q) -- (b);
        \fi
      \end{scope}
    }
    \ifnum#1=1
      \node at (0,1.4) {$F$: two cycles};
    \else
      \node at (0,1.4) {$F$: one cycle};
    \fi
    \draw[->,line width=.7pt] (0,-1.15) -- (0,-1.55);
    \ifnum#1=3
      \node at (0,-4) {Result: two cycles};
    \else
      \node at (0,-4) {Result: one cycle};
    \fi
  \end{tikzpicture}%
}

\begin{subfigure}[t]{.31\linewidth}
  \centering
  \drawcutcase{1}
  \caption{$\gamma$ and $f$ on different cycles.}
  \label{fig:hc-add-cut-two}
\end{subfigure}
\hfill
\begin{subfigure}[t]{.31\linewidth}
  \centering
  \drawcutcase{2}
  \caption{Traversal $p\to q$.}
  \label{fig:hc-add-cut-good}
\end{subfigure}
\hfill
\begin{subfigure}[t]{.31\linewidth}
  \centering
  \drawcutcase{3}
  \caption{Traversal $q\to p$.}
  \label{fig:hc-add-cut-bad}
\end{subfigure}

\caption{Adding a cut at $f=pq$: remove $\gamma,f$ and add $pa,qb$.
The upper diagrams show $F$, and the lower diagrams show the result.
Thin lines represent paths with internal vertices omitted.
Dashed edges are removed, and thick edges are added.
In (b) and (c), the arrows on $\gamma$ and $f$ indicate the
orientation of $F$ along $\gamma$ from $a$ to $b$. \textit{The authors used ChatGPT (OpenAI, GPT-6.2) to draft the TikZ code}.}
\label{fig:hc-add-cut}
\end{figure}
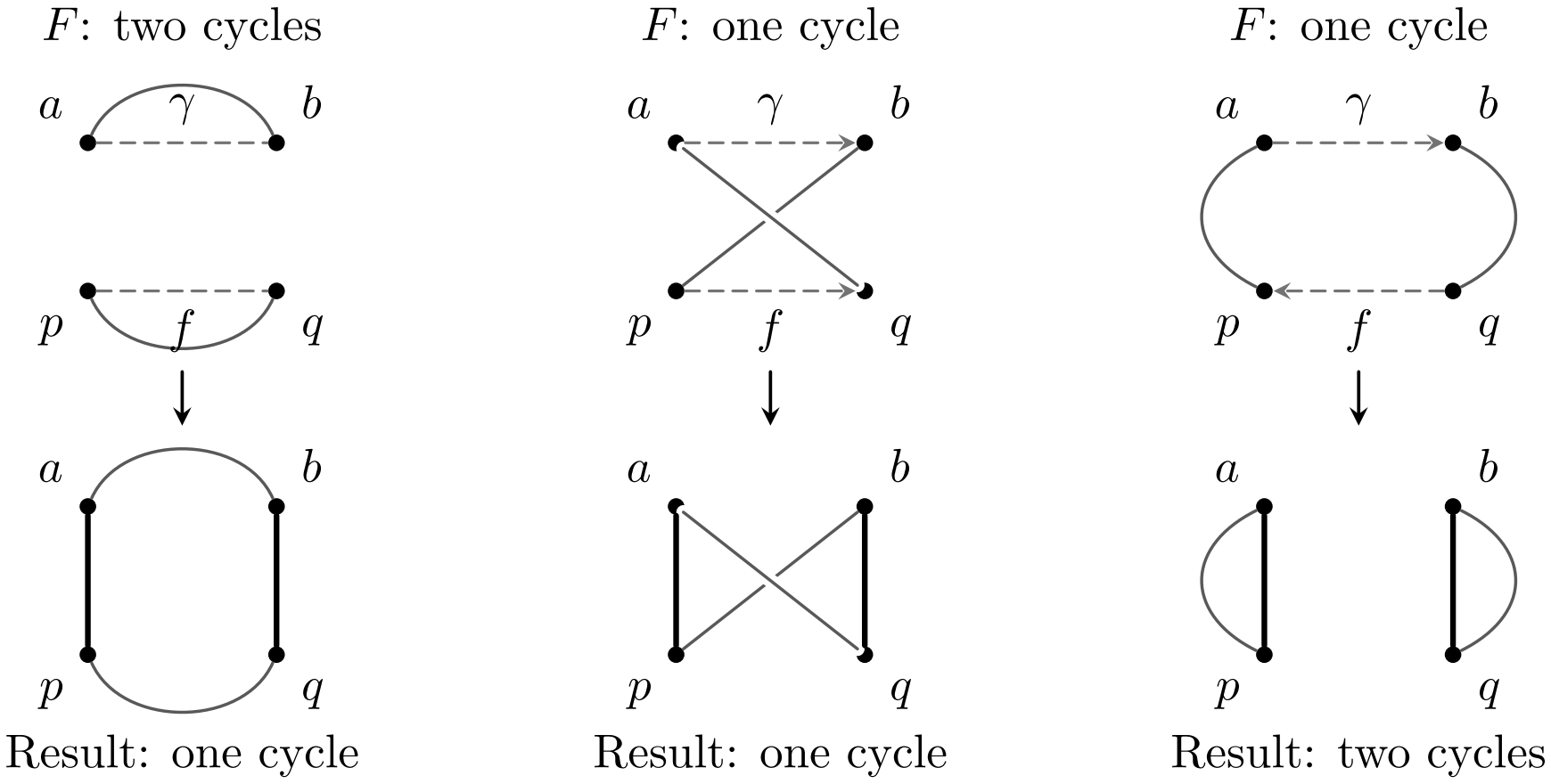

For any used edge $f\in D((a,b))$, adding a cut using $\gamma$
gives one cycle exactly when $f$ lies in a good segment.
Indeed, if $F$ has two cycles, the operation joins them exactly
when $f$ and $\gamma$ lie on different cycles
(\cref{fig:hc-add-cut-two}). Suppose now that
$F$ has one cycle, oriented along $\gamma$ from $a$ to $b$.
If it traverses $f=pq$ from $p$ to $q$, deleting $\gamma,f$
leaves paths from $b$ to $p$ and from $q$ to $a$. The new
attachments $pa,qb$ join these paths into one cycle
(\cref{fig:hc-add-cut-good}). If $f$ is traversed from $q$ to $p$,
the remaining paths join $a$ to $p$ and $b$ to $q$.
Each new attachment then closes one of these paths, creating
two cycles (\cref{fig:hc-add-cut-bad}).

\begin{lemma}\label{lem:hc-connectivity}
Let $F$ and $\gamma$ be as above. Let $e$ be a cut of $F$, and let
$\delta$ be a new auxiliary edge of its type. Then
$\mathsf E_\delta(F,e)$ is connected if and only if exactly
one of the two segments incident to $e$ is good for $(F,\gamma)$.
\end{lemma}

\begin{figure}[htbp]
\centering
\tikzset{
  erase vertex/.style={circle,fill=black,inner sep=0pt,
                       minimum size=3.5pt},
  erase path/.style={draw=black!65,line width=.65pt},
  erase attachment/.style={draw=black!55,densely dashed,
                           line width=.6pt},
  erase new edge/.style={draw=black,line width=1.2pt}
}
\newcommand{\drawerasecase}[1]{%
  \begin{tikzpicture}[x=1cm,y=1cm,font=\small,>=stealth,
                      line cap=round,line join=round]
    \path[use as bounding box] (-1.65,-4.15) rectangle (1.65,1.6);
    \foreach \stage/\shift in {0/0,1/-2.7} {
      \begin{scope}[yshift=\shift cm]
        \node[erase vertex,label=above left:$x$]  (x) at (-.7,.55) {};
        \node[erase vertex,label=above right:$y$] (y) at ( .7,.55) {};
        \node[erase vertex,label=below left:$u$]  (u) at (-.7,-.55) {};
        \node[erase vertex,label=below right:$v$] (v) at ( .7,-.55) {};

        \ifcase#1\relax
        \or
          \draw[erase path]
            (u) .. controls (-1.3,-.25) and (-1.3,.25) .. (x);
          \draw[erase path]
            (y) .. controls (1.3,.25) and (1.3,-.25) .. (v);
        \or
          \draw[erase path] (x) -- (v);
          \draw[erase path,
                preaction={draw=white,line width=3pt}] (y) -- (u);
        \or
          \draw[erase path]
            (x) .. controls (-.45,1.1) and (.45,1.1) .. (y);
          \draw[erase path]
            (u) .. controls (-.45,-1.1) and (.45,-1.1) .. (v);
        \fi

        \ifnum\stage=0
          \ifnum#1=1
            \draw[erase attachment] (u) -- (x) (v) -- (y);
          \else
            \draw[erase attachment,->] (u) -- (x);
            \ifnum#1=2
              \draw[erase attachment,->] (v) -- (y);
            \else
              \draw[erase attachment,->] (y) -- (v);
            \fi
          \fi
        \else
          \draw[erase new edge] (x) -- node[above] {$\delta$} (y);
          \draw[erase new edge] (u) -- node[below] {$e$} (v);
        \fi
      \end{scope}
    }
    \ifnum#1=1
      \node at (0,1.4) {$F$: two cycles};
    \else
      \node at (0,1.4) {$F$: one cycle};
    \fi
    \draw[->,line width=.7pt] (0,-1.15) -- (0,-1.55);
    \ifnum#1=3
      \node at (0,-4) {Result: two cycles};
    \else
      \node at (0,-4) {Result: one cycle};
    \fi
  \end{tikzpicture}%
}

\begin{subfigure}[t]{.31\linewidth}
  \centering
  \drawerasecase{1}
  \caption{$u$ and $v$ on different cycles.}
  \label{fig:hc-erase-cut-two}
\end{subfigure}
\hfill
\begin{subfigure}[t]{.31\linewidth}
  \centering
  \drawerasecase{2}
  \caption{Opposite segment directions.}
  \label{fig:hc-erase-cut-opposite}
\end{subfigure}
\hfill
\begin{subfigure}[t]{.31\linewidth}
  \centering
  \drawerasecase{3}
  \caption{Same segment direction.}
  \label{fig:hc-erase-cut-same}
\end{subfigure}

\caption{Erasing a cut at $e=uv$: remove the attachments $ux,vy$
and add $e,\delta$, where $x,y\in Y$ and $\delta$ joins $x$ to $y$.
The upper diagrams show $F$, and the lower diagrams show
$\mathsf E_\delta(F,e)$. Thin lines represent paths with internal
vertices omitted. Dashed edges are removed, and thick edges are added.
In (b) and (c), the arrows on the attachments follow the orientation
of $F$ along $\gamma$ from $a$ to $b$. \textit{The authors used ChatGPT (OpenAI, GPT-6.2) to draft the TikZ code}.}
\label{fig:hc-erase-cut}
\end{figure}
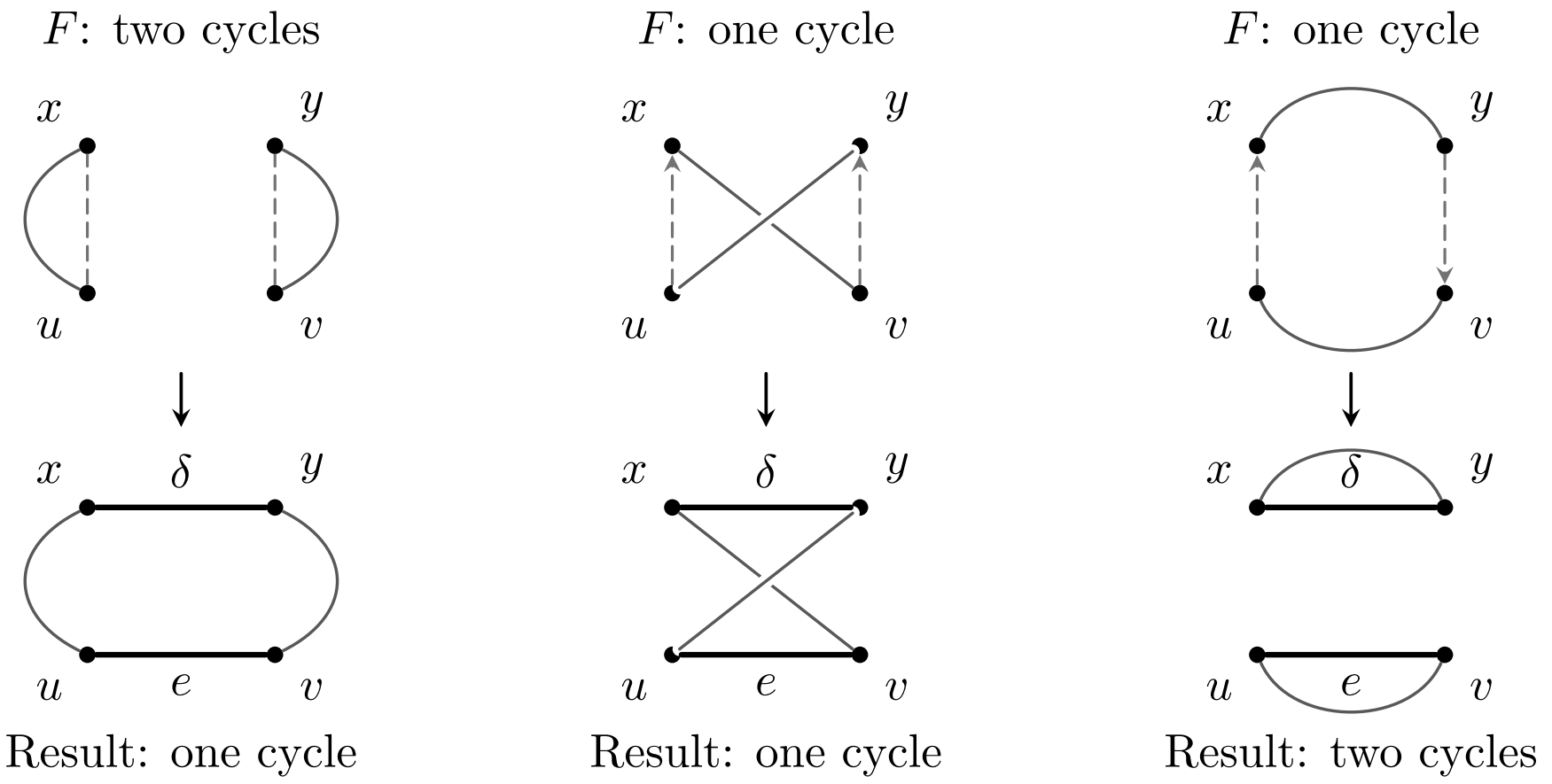

\begin{proof}
Write $e=uv$, with $u$ on the left, and let its attachments
be $ux,vy$. Erasing $e$ replaces them by $uv,\delta$,
where $\delta$ joins $x$ and $y$.

If $F$ has two cycles, this operation joins them exactly when
$u$ and $v$ lie on different cycles (\cref{fig:hc-erase-cut-two}).
Otherwise the cycle not containing $u,v$ remains a separate
component. Thus the result is connected exactly when one of
the two segments is good.

Suppose that $F$ has one cycle, oriented along $\gamma$.
If the two segments are traversed in opposite directions,
the attachments $ux,vy$ are both directed towards
$Y$ or both away from $Y$. Deleting them leaves two paths,
which $uv,\delta$ join into one cycle
(\cref{fig:hc-erase-cut-opposite}). If the segments are
traversed in the same direction, the remaining paths have
endpoints $u,v$ and $x,y$, respectively. The new
edges close these paths separately, creating two cycles
(\cref{fig:hc-erase-cut-same}). Again, the result is connected
exactly when one of the two segments is good.
\end{proof}

\subsection{Marking edges}\label{sec:mark}

We now mark edges of $G-Y$ so that, if $G$ has a Hamiltonian cycle,
it has one whose cuts are all marked.

Suppose that $G$ has a Hamiltonian cycle. Choose one, $H$,
minimizing the sum of the indices of the edges it cuts. Recall that $H$
has fewer than $K$ real and virtual cuts in total. We first examine
when one or two cuts can be moved to earlier edges.

Fix a cut $e_i$ of type $A$. Erase it, introducing
an auxiliary edge $\gamma$:
\[
    F=\mathsf E_\gamma(H,e_i).
\]
The segment containing $e_i$ is good for $(F,\gamma)$, since
adding the cut back restores $H$. If an earlier edge $e_j$
in the global order is used by $H$ and admissible for $A$, the segment containing it
cannot be good. Otherwise, adding the cut at $e_j$ instead
would give a Hamiltonian cycle with a smaller sum of cut indices, which contradicts the choice of $H$.

Suppose now that a real cut $e_r$ with $r<i$ has a good segment
on one side and a segment that is not good on the other. Write $B$
for its type. By \cref{lem:hc-connectivity}, erasing $e_r$ gives one cycle:
\[
             C=\mathsf E_\delta(F,e_r),
             \qquad r<i,
\]
where $\delta$ is a new auxiliary edge of type $B$.
The cycle $C$ contains exactly two auxiliary edges,
$\gamma$ and $\delta$.

We can now move both cuts to earlier edges if, strictly before
$e_r$, there is a subpath whose edges are all used by $H$,
whose first and last edges are admissible for $A$, and which
contains an edge admissible for $B$ strictly between them.
Write these three edges as $e_p,e_q,e_t$, so that
\[
       p<q<t<r,\qquad e_p,e_t\in D(A),\qquad e_q\in D(B).
\]
Every edge of this subpath is also used by $C$.
First add a cut at $e_q$, using $\delta$:
\[
                         F'=\mathsf A_\delta(C,e_q).
\]
Erasing this new cut restores the connected graph $C$.
Hence \cref{lem:hc-connectivity}, applied to $F'$ and
$\gamma$, says that exactly one of the two segments next to
$e_q$ is good. The edges $e_p$ and $e_t$ lie in these two
segments. Adding a cut at the one in the good segment,
using $\gamma$, gives a Hamiltonian cycle of $G$.
Its cuts are those of $H$, with $e_i,e_r$ replaced by $e_q$
and one of $e_p,e_t$. Both new cuts precede $e_r$, so their
index sum is smaller. This contradicts the choice of $H$.
Therefore no such subpath can occur before a real cut $e_r$
with exactly one good segment next to it.

We next use these observations to decide which edges to mark.
If $e_i$ is among the first $K$ edges admissible for $A$,
marking these edges suffices. Otherwise, among the last $K$
admissible edges before $e_i$, choose an edge $e_j$ used by
$H$. Such an edge exists because $H$ has fewer than $K$ real
cuts. There are at most $K$ admissible edges strictly after
$e_j$ and up to $e_i$, including $e_i$.

In $F$, the segment containing $e_j$ is not good for
$(F,\gamma)$, whereas the segment containing $e_i$ is good.
Follow the segments in the global order from $e_j$ towards
$e_i$, and take the first good segment. Its predecessor is
not good. The boundary between these two segments is a real
or virtual cut strictly between $e_j$ and $e_i$. If it is virtual, then
$e_i$ is among the first $K$ edges admissible for $A$ after
this virtual cut. We can therefore cover this case by
marking these edges after every virtual cut.

It remains to consider a real cut $e_r$ of type $B$.
Let $e_s$ be the first edge admissible for $A$ strictly after
$e_r$. Since $j<r<i$, the edge $e_i$ is among the first $K$
admissible edges starting at $e_s$.

To identify the possible edges $e_s$ from $G$ alone, define $S_{B,A}$
as follows. For every edge admissible for $B$, take the
first edge admissible for $A$ strictly after it in the global order,
if one exists. The set $S_{B,A}$ consists of the distinct
edges obtained this way. In particular, $e_s\in S_{B,A}$.

We claim that $e_s$ is among the earliest $3K$ edges of $S_{B,A}$.
Otherwise, take $3K$ earlier edges from this set, with indices
\[
                         s_1<\cdots<s_{3K}<s.
\]
All of them are admissible for $A$, so $s_{3K}\le r$:
there is no edge admissible for $A$ strictly between $e_r$
and $e_s$.

Group these edges into consecutive triples. For each
$h=1,\ldots,K$, consider the interval from $e_{s_{3h-2}}$
through $e_{s_{3h}}$, including any virtual cuts between
them. Its first and last edges are admissible for $A$.
Since $e_{s_{3h}}\in S_{B,A}$, some edge $e_b$ admissible
for $B$ has $e_{s_{3h}}$ as the first edge admissible for
$A$ after it. Thus
\[
                  s_{3h-2}<s_{3h-1}\le b<s_{3h}.
\]
Indeed, if $b<s_{3h-1}$, then $e_{s_{3h-1}}$ would be an
earlier admissible edge after $e_b$. Each of the $K$
intervals therefore contains an edge admissible for $B$
strictly between its two end edges.

These intervals are disjoint in the global order.
There are fewer than $K$ real and virtual cuts in total,
so one interval contains neither. It lies strictly before
$e_r$: its last edge has index at most $r$, and it cannot
be $e_r$ because $e_r$ is a real cut. This is exactly the
interval ruled out above, proving the claim.

We have therefore obtained the following marking rule:
\begin{enumerate}
\item For every type $A\in Y^2$, mark the first $K$ edges
      admissible for $A$ in the global order. Also mark
      the first $K$ such edges after each virtual cut.
      Each search continues through the global order,
      across any later virtual cuts. If fewer than $K$
      such edges remain, mark all of them.
\item For every ordered pair of types $B,A$, form $S_{B,A}$.
      Take its earliest $3K$ edges, or all of them if there are
      fewer. For each chosen edge, mark it and the next
      $K-1$ edges admissible for $A$ in the global order.
      If fewer than $K-1$ follow it, mark all of them.
\end{enumerate}
We allow $B=A$. All selections use the original sets $D(A)$,
including edges that have already been marked.
Every choice depends only on $G$.

For every cut of $H$, the preceding argument places it among
the edges selected in one of these two steps. Thus we have
proved the following.

\begin{lemma}\label{lem:hc-marked}
If $G$ has a Hamiltonian cycle, it has one that cuts only
marked edges.
\end{lemma}

\subsection{Constructing the kernel}\label{sec:kernel}

On each path of $G-Y$, retain its endpoints and both endpoints
of every marked edge. Delete all edges from $Y$ to the other
path vertices.

By \cref{lem:hc-marked}, a Hamiltonian cycle that cuts
only marked edges survives these deletions.  Every path vertex that was not retained now has degree two.
Between consecutive retained vertices, replace any nonempty
sequence of these degree-two vertices by a single new vertex
adjacent to the same endpoints. A Hamiltonian cycle must
traverse the entire sequence, and the new vertex forces the
same traversal. This preserves Hamiltonicity in both directions.

There are $K^2$ types. The first marking step uses $c$
starting positions: the beginning of the global order and
the positions after its $c-1$ virtual cuts. At each starting
position, it marks at most $K$ edges for each type, giving
at most $cK^3$ edges in total.

The second step considers $K^4$ ordered pairs of types.
For each pair, it chooses at most $3K$ edges and marks at
most $K$ edges for each choice. Thus the total number of
marked edges is at most
\[
                         cK^3+3K^6=O(K^6),
\]
where we use $c\le K$.

The number of retained path vertices is at most twice the
number of marked edges plus $2c$. Shortening the paths adds
at most one vertex between consecutive retained vertices,
so the output has $O(K^6)$ vertices. Each path vertex has at
most $K$ neighbors in $Y$, giving $O(K^7)$ edges in total.
Deleting $Y$ still leaves a collection of paths, so the
feedback vertex number of the output is at most $K\le 6k$.

All steps take deterministic polynomial time.
Including the small instances returned during preprocessing,
we obtain a kernel with $O(k^6)$ vertices and
$O(k^7)$ edges. An adjacency-list encoding uses
$O(k^7\log k)$ bits. This proves \cref{thm:hc}.

\section{Bounded treewidth}\label{sec:boundary}

\cref{thm:hc,thm:tsp} give a classification for deletion to graphs
of bounded treewidth. For a fixed integer $t\ge0$, let
\[
       \delta_t(G)=\min\{|X|:\operatorname{tw}(G-X)\le t\}.
\]
Then $\delta_0$ is the vertex cover number and $\delta_1=\fvs$.

\begin{corollary}\label{cor:boundary}
Assume $\mathrm{NP}\nsubseteq\mathrm{coNP}/\mathrm{poly}$. Parameterized
by $\delta_t$, \hc\ has a polynomial kernel exactly for $t=0,1$,
and \gtsp\ has a polynomial kernel exactly for $t=0$.
\end{corollary}

\begin{proof}
For $t=0$, both kernels are known~\cite{bjk,blazej,vanbevern}.
\cref{thm:hc,thm:tsp} settle $t=1$. For \gtsp, the
negative result also holds for every $t\ge2$, since
$\delta_t(G)\le\delta_1(G)$. For \hc, use the lower bound of
Bodlaender, Jansen and Kratsch~\cite{bjk} for graphs supplied with a
set $X$ whose deletion leaves an outerplanar graph. Outerplanar graphs
have treewidth at most two, so $\delta_t(G)\le |X|$ for every $t\ge2$.
A kernel of size polynomial in $\delta_t(G)$ would give a kernel of
size polynomial in $|X|$ for their problem. Its output graph could be
supplied with its entire vertex set as a modulator.
\end{proof}

The proofs leave a narrower question about \gtsp. A caterpillar in
our reduction can have arbitrarily many vertices of degree three.
What happens if the supplied set $X$ leaves only paths of arbitrary
length? For paths of any fixed bounded length a polynomial kernel is
known~\cite{blazej}.

\section*{Declaration of competing interests}

The authors declare that they have no competing interests.

\section*{Funding}

This research received no specific grant from funding agencies
in the public, commercial, or not-for-profit sectors.

\section*{Declaration of generative AI and AI-assisted technologies
in the manuscript preparation process}

During the preparation of this work, the authors used ChatGPT
(OpenAI, GPT-6.2) to assist with language editing, the preparation of TikZ
diagrams, and the development and presentation of mathematical
arguments. The authors reviewed and revised the resulting material,
checked all proofs and figures, and take full responsibility for
the content of the article.

\end{document}